\documentclass{article}
\usepackage{arxiv}
\usepackage[utf8]{inputenc}
\usepackage[T1]{fontenc}
\usepackage{amsmath,amsfonts,amssymb,bm}
\usepackage{graphicx,booktabs,array,tabularx}
\usepackage{algorithm,algorithmic}
\usepackage[caption=false,font=small]{subfig}
\usepackage{microtype}
\usepackage{authblk}
\usepackage{natbib}
\usepackage{url}
\usepackage[hidelinks]{hyperref}
\usepackage{doi}
\usepackage{cleveref}
\usepackage{placeins}

\newcommand{\method}{H-MCGF}
\newcommand{\ranknorm}{\operatorname{ranknorm}}
\newcommand{\Nset}{\mathcal{N}}
\newcommand{\Vset}{\mathcal{V}}
\newcommand{\Eset}{\mathcal{E}}
\newcommand{\Mset}{\mathcal{M}}

\title{A Heterogeneity-Guided Multi-Centroid\\Gravitational Field Model for Identifying\\Influential Nodes in Complex Networks}
\date{December 4, 2026}
\renewcommand{\shorttitle}{H-MCGF for Identifying Influential Nodes in Complex Networks}

\author[1]{Zixi Zhuang}
\author[1,2,*]{Xujie Li}
\author[3,4]{Ying Sun}
\author[1]{Yan Gu}
\author[5]{Haotian Li}
\author[6]{Jiayi Huang}
\affil[1]{College of Computer Science and Software Engineering, Hohai University, Nanjing 210098, China}
\affil[2]{State Key Laboratory of Networking and Switching Technology, \mbox{Beijing University of Posts and Telecommunications, Beijing 100876, China}}
\affil[3]{College of Information Science and Engineering, Hohai University, Nanjing 210098, China}
\affil[4]{School of Information Technology, Jiangsu Open University, Nanjing 210036, China}
\affil[5]{Nanjing Audit University, Nanjing 211800, China}
\affil[6]{King's College London, London WC2R 2LS, U.K.}

\hypersetup{
  pdftitle={A Heterogeneity-Guided Multi-Centroid Gravitational Field Model for Identifying Influential Nodes in Complex Networks},
  pdfauthor={Zixi Zhuang, Xujie Li, Ying Sun, Yan Gu, Haotian Li, Jiayi Huang},
  pdfsubject={Influential node identification in complex networks},
  pdfkeywords={Complex networks, gravity centrality, influential node identification, spreading dynamics, structural heterogeneity}
}

\begin{document}
\maketitle
\begingroup
\renewcommand{\thefootnote}{\fnsymbol{footnote}}
\footnotetext[1]{Corresponding author: Xujie Li (\href{mailto:lixujie@hhu.edu.cn}{\texttt{lixujie@hhu.edu.cn}}).}
\endgroup

\begin{abstract}
Single-source spreading influence in complex networks depends jointly on local neighborhood structure and global topological position. However, existing gravity-based centrality methods face a trade-off between interaction range and computational cost. Local truncation may overlook the long-range effects of dispersed cores, whereas extending the interaction range increases node-pair distance calculations and interaction aggregation. To address this limitation, we propose a Heterogeneity-guided Multi-centroid Gravitational Field model (H-MCGF). The model uses three-hop reachability to characterize local node mass and constructs path impedance from structural heterogeneity. It groups nodes with similar structural roles into coherent core regions and represents these regions using equivalent masses and multiple centroids. Regional fields are superposed through impedance shortest paths to capture the global effects of dispersed cores. The resulting field response is fused with local mass using a fixed weight to obtain node influence scores. Susceptible-infected-recovered (SIR) experiments on 15 empirical networks across seven transmission-rate factors show that H-MCGF outperforms nine structural baselines in overall ranking performance, with lower mean runtime than the closest-performing baseline. Ablation results support the complementary contributions of local mass and regional fields, as well as the benefits of impedance distance and multiple regional sources. The proposed method offers a practical balance between ranking accuracy and computational cost.
\end{abstract}

{\small\keywords{Complex networks \and gravity centrality \and influential node identification \and spreading dynamics \and structural heterogeneity}}

\section{Introduction}
\label{sec:introduction}
Complex networks represent systems such as social, transportation, communication, biological, and infrastructure systems through nodes and their interactions, providing a unified topological representation for analyzing spreading, coordination, and failure processes. In these systems, identifying nodes with strong spreading capability helps reveal the structural basis of spreading and provides support for immunization-resource allocation, information-diffusion management, and network-risk intervention. It should be noted that node importance is closely related to the specific task: classical centrality focuses on a node's position in the network structure \citep{freeman1978centrality}; targeted-removal studies examine the effect of node failure on overall connectivity \citep{albert2000error}; influence maximization concerns the joint selection of multiple seeds; and single-source spreading ranking evaluates the diffusion outcome when each node serves as the unique spreading source. These tasks have different objectives and evaluation procedures and therefore cannot be treated as equivalent \citep{lu2016vital}. Previous studies have also shown that high-degree nodes are not necessarily the most effective spreaders, whereas the core level occupied by a node can provide discrimination beyond degree information \citep{kitsak2010spreaders}.

This study focuses on single-source SIR spreading-influence ranking in simple, unweighted, undirected, and static networks. The method computes node structural scores using only network topology and compares the resulting ranking with the ranking of the mean final outbreak size obtained when each node is used separately as the unique initial infected seed under specified SIR conditions.

Early structural rankings mainly focused on local connection size and core position. Degree centrality (DC) describes a node's one-hop connectivity capability, while K-shell decomposition characterizes its core level through recursive peeling. However, the many ties within the same shell and the core-like-group phenomenon can limit ranking resolution \citep{liu2015corelike}. To supplement information omitted by degree or shell value alone, ClusterRank and HIndex introduce local structures such as neighbor connectivity and clustering features, and neighbor-degree sequences, respectively \citep{chen2013clusterrank,lu2016hindex}. Subsequently, semi-local centrality, mixed degree decomposition, maximum core distance, and neighborhood coreness further expand the neighborhood range or refine shell-level discrimination \citep{chen2012semilocal,zeng2013mdd,liu2013coredistance,bae2014neighborhoodcoreness}. Redundant-link filtering, WKSDN, Bubble, and HKEN enhance structural representation from the perspectives of edge information, shell-layer neighborhoods, and hierarchical extension, respectively \citep{liu2015redundantlinks,namtirtha2020wksdn,esfandiari2025bubble,wang2026hken}. A related survey systematically summarizes the development of K-shell methods and their variants \citep{maji2020kshellsurvey}. Overall, these methods effectively use local and mesoscopic information, but finite-neighborhood statistics may still be insufficient to distinguish the spreading potential of nodes with similar local structure but different global positions.

The incorporation of path, edge, and multiscale information further broadens the structural range used for node ranking. LFIC aggregates local information using distance layers and distance decay \citep{zhang2022lfic}. Path-diversity centrality and link significance characterize spreading structure from the perspectives of path overlap and the spreading significance of edges, respectively \citep{chen2013pathdiversity,wan2018linksignificance}. ICDC, SLGC, CVR, and HLPRank construct composite scores using various local, hierarchical, and global features \citep{chiranjeevi2023icdc,liu2024slgc,liu2025cvr,wang2026hlprank}. These studies indicate that topological information over a wider range can improve node discrimination, but how to effectively represent the effect of distant structure on node spreading potential remains an important issue.

Gravity-inspired centrality provides an intuitive framework for jointly organizing node attributes, network distance, and interaction range. KShellGravity and DegreeGravityField use shell value and degree as mass, respectively, and apply shortest-path distance decay within a finite number of hops \citep{ma2016kshellgravity,li2019gravity}. Subsequent studies have extended the model mainly in terms of node mass, spreading distance, and interaction range. These extensions include mass construction based on shell position, Laplacian centrality, multi-feature fusion, and topological potential \citep{yang2021improvedgravity,zhang2022laplaciangravity,li2025multifeaturegravity,mao2021tps}; spreading-geometry modeling based on effective distance \citep{brockmann2013effective,shang2021effectivegravity}; and improvements based on random walks, composite spreading, and dynamic interaction radii \citep{zhao2022rwgravity,curado2023rrwg,chen2025dynamicradius}. Recent methods such as NPGC and GBED further introduce neighborhood edge weights, spreading distances, and effective coverage ranges into gravity scoring \citep{feng2026npgc,liu2026gbed}. These methods enhance awareness of nonlocal structure but also highlight the trade-off between interaction range and computational cost. A finite radius controls distance searches and the accumulation of node interactions but may omit the long-range effects of dispersed cores, whereas expanding the interaction range usually requires processing more node-pair distances and interactions.

Therefore, this study asks how to introduce the global effects of multiple dispersed cores while retaining the ability of finite-neighborhood structure to discriminate nodes, without building global information entirely on large-scale pairwise interactions and repeated distance searches. In other words, a compact global structural representation is needed to balance global-effect characterization and computational cost.

\citet{kister2023structural} found that nodes occupying similar structural positions in temporal contact networks may exhibit similar infection states and infection times, suggesting a statistical association between structural roles and spreading responses. Motivated by this observation, we organize nodes with similar structural roles into relatively consistent local structural units. We further draw on the ideas of equivalent mass sources and field superposition to compress the effects of multiple nodes within a region into a small number of equivalent sources that preserve the region's overall effect. This approach retains finite-neighborhood information at the node level while introducing the long-range effects of dispersed cores through regional representations.

Accordingly, we propose the Heterogeneity-guided Multi-centroid Gravitational Field model (\method{}). The model uses DistanceReachability within a finite radius to describe local reachable mass and constructs edge impedance from structural-role differences between adjacent nodes. It then forms multiple core regions with relatively homogeneous internal structure under heterogeneity constraints and represents each region by its equivalent mass and one or more tied medoids as a finite set of sources. The fields generated by multiple regions are superposed through impedance shortest paths to obtain a node's global field response, which is fused with local mass using a fixed weight. Thus, H-MCGF organizes global information through regional equivalent representations rather than simply expanding the interaction radius of each node.

The main contributions of this study are as follows:
\begin{enumerate}
  \item We propose a structural-role heterogeneity and path-impedance representation. Shell-rank differences and degree--shell residual differences characterize changes in the structural roles at the two ends of an edge, assigning different costs to paths with the same ordinary hop count but different structural transitions.
  \item We propose a heterogeneity-constrained representation of multi-regional mass sources. Structurally consistent regions are compressed into equivalent masses and tied-medoid sets, representing multiple dispersed cores with a finite number of regional sources.
  \item We propose a fixed local--global fusion mechanism. Regional global response is characterized by a multi-centroid field and fused with local reachable mass using a fixed weight; tie-aware rules preserve structural equivariance under node relabeling.
  \item We compare the complete model with nine structural baselines on 105 network--transmission-rate settings formed by 15 empirical networks and seven transmission-rate factors, evaluating overall ranking, Top-$k$ identification, rank-position error, and computational efficiency.
\end{enumerate}

The first three contributions concern the method design; component ablations further compare the local term, field term, impedance distance, and regional-source representation.

The remainder of this paper is organized as follows. Section~\ref{sec:problem} presents the network representation, node-relabeling equivariance, and single-source SIR ranking task. Section~\ref{sec:method} introduces the components of \method{}. Section~\ref{sec:experimental-results} reports the experimental settings and results. Section~\ref{sec:conclusion} concludes the paper with the main findings and scope of applicability.

\section{Problem Definition and Preliminaries}
\label{sec:problem}

\subsection{Network Representation and Conventions}
The raw data may contain directions, weights, parallel edges, self-loops, or multiple connected components. To compare structural scoring methods under unified topological conditions, we project directed edges to undirected edges, ignore edge weights, merge parallel edges, remove self-loops and isolated nodes, and retain the largest connected component. The data sources, preprocessing procedure, and statistics of the processed networks are described in Section~\ref{sec:experiments}. After unified preprocessing, we represent each network as a finite, simple, connected, undirected, and unweighted graph
\begin{equation}
  G=(\Vset,\Eset),
\end{equation}
where $\Vset$ and $\Eset$ denote the node and edge sets, respectively, and $n=|\Vset|$ and $m=|\Eset|$. For any node $v\in\Vset$, its neighborhood and degree are defined as
\begin{equation}
  \Nset(v)=\{u\in\Vset:(u,v)\in\Eset\},
  \qquad
  k_v=|\Nset(v)|.
\end{equation}
The ordinary shortest-path distance between nodes $u$ and $v$ is denoted by $d(u,v)$. Because only the largest connected component is retained, $d(u,v)$ is finite for every pair of nodes.

Our method computes node scores using only network topology; node identifiers or names are used only to distinguish nodes. Let $\pi:\Vset\rightarrow\Vset'$ be an arbitrary node relabeling, and let $\pi(G)$ denote the graph obtained by renaming nodes while preserving connectivity. A structural score should satisfy
\begin{equation}
  S_{\pi(G)}\bigl(\pi(v)\bigr)=S_G(v),
  \qquad \forall v\in\Vset.
  \label{eq:relabel-contract}
\end{equation}
That is, changing node names alone should not change the score of the corresponding node. If two nodes occupy completely symmetric structural positions, topology alone cannot reasonably distinguish them, so their tie should be preserved. Accordingly, H-MCGF does not use node identifiers, input order, or region identifiers to break structural ties during seed selection, region assignment, or centroid selection.
\subsection{Single-Source SIR Spreading Influence}

The SIR model divides nodes into susceptible, infected, and recovered states
\citep{hethcote2000sir}. Its basic state transitions are represented as
\begin{equation}
  \mathrm{S}+\mathrm{I}
  \xrightarrow{\beta}
  \mathrm{I}+\mathrm{I},
  \qquad
  \mathrm{I}
  \xrightarrow{\gamma}
  \mathrm{R},
  \label{eq:sir}
\end{equation}
where $\beta$ and $\gamma$ denote the infection and recovery parameters, respectively. An infected node can move its susceptible neighbors to the infected state. After recovery, a node no longer participates in spreading and does not return to the susceptible state.

To evaluate the single-source spreading capability of node $v$, we use $v$ as the unique initial infected node and set all other nodes to the susceptible state. The initial conditions are
\begin{equation}
  \mathcal{S}_0^{(v)}
  =
  \Vset\setminus\{v\},
  \qquad
  \mathcal{I}_0^{(v)}
  =
  \{v\},
  \qquad
  \mathcal{R}_0^{(v)}
  =
  \varnothing.
  \label{eq:sir-initial}
\end{equation}
The spreading process continues until no infected node remains in the network. For one random spreading realization $\omega$, the termination time and final outbreak size are defined as
\begin{equation}
  \begin{aligned}
    T_v(\omega)
    &=
    \inf
    \left\{
      t\geq 0:
      \mathcal{I}_t^{(v)}(\omega)=\varnothing
    \right\},\\
    R_\infty^{(v)}(\beta,\gamma;\omega)
    &=
    \left|
      \mathcal{R}_{T_v(\omega)}^{(v)}(\omega)
    \right|.
  \end{aligned}
  \label{eq:sir-outbreak}
\end{equation}
Because no infected node remains at termination, $R_\infty^{(v)}(\beta,\gamma;\omega)$ equals the total number of nodes ever infected in that realization, including the initial infected node $v$.

SIR spreading is stochastic, so a single simulation cannot reliably represent a node's spreading capability. We define the single-source spreading influence of node $v$ under given spreading parameters as the expected final outbreak size:
\begin{equation}
  F_v(\beta,\gamma)
  =
  \mathbb{E}_{\omega}
  \left[
    R_\infty^{(v)}(\beta,\gamma;\omega)
  \right].
  \label{eq:sir-truth}
\end{equation}
Equation~\eqref{eq:sir-truth} is a theoretical expectation, which is estimated in the experiments using independent Monte Carlo simulations. Suppose that each node is simulated $M$ times independently under $(\beta,\gamma)$, with realizations $\omega_1,\omega_2,\ldots,\omega_M$. Then
\begin{equation}
  \widehat{F}_v^{(M)}(\beta,\gamma)
  =
  \frac{1}{M}
  \sum_{r=1}^{M}
  R_\infty^{(v)}(\beta,\gamma;\omega_r).
  \label{eq:sir-monte-carlo}
\end{equation}

When the recovery parameter $\gamma$ is fixed in all experiments, we write the two quantities above as
\[
F_v(\beta)
=
F_v(\beta,\gamma),
\qquad
\widehat{F}_v^{(M)}(\beta)
=
\widehat{F}_v^{(M)}(\beta,\gamma).
\]
Spreading influence is not a fixed property determined solely by network topology; it results from the joint effects of network structure, the spreading model, and spreading parameters. Even when graph $G$ is unchanged, different $\beta$ or $\gamma$ values may produce different outbreak ranges and relative node rankings. Under weak spreading conditions, the process may terminate early; under strong spreading conditions, large outbreaks may compress the differences between initial nodes. We therefore construct separate SIR reference rankings under multiple transmission-rate settings to evaluate the stability of the same structural score across spreading states.

\subsection{Problem Formulation}

Based on the definitions above, we aim to construct a node-influence scoring function that depends only on network topology:
\begin{equation}
  S_G:\Vset\rightarrow\mathbb{R},
  \qquad
  v\mapsto S_v,
  \label{eq:problem-score}
\end{equation}
where $S_v$ denotes the structural influence score of node $v$. For a fixed network $G$, the scoring function does not use node attributes, spreading parameters, SIR simulation results, or other spreading labels as inputs, and outputs a fixed set of node scores. The predicted ranking is obtained by sorting $S_v$ in descending order, with ties preserved.

For given spreading parameters $(\beta,\gamma)$, the experimental reference ranking is obtained by sorting the node spreading-influence estimates $\widehat{F}_v^{(M)}(\beta,\gamma)$ in descending order. We examine the agreement between the predicted ranking and the SIR reference rankings under different transmission rates. The evaluation metrics and aggregation procedure are described in Section~\ref{sec:experiments}.

\section{The H-MCGF Method}
\label{sec:method}

\subsection{Design Overview}

\begin{figure}[!htbp]
  \centering
  \includegraphics[width=0.94\textwidth]{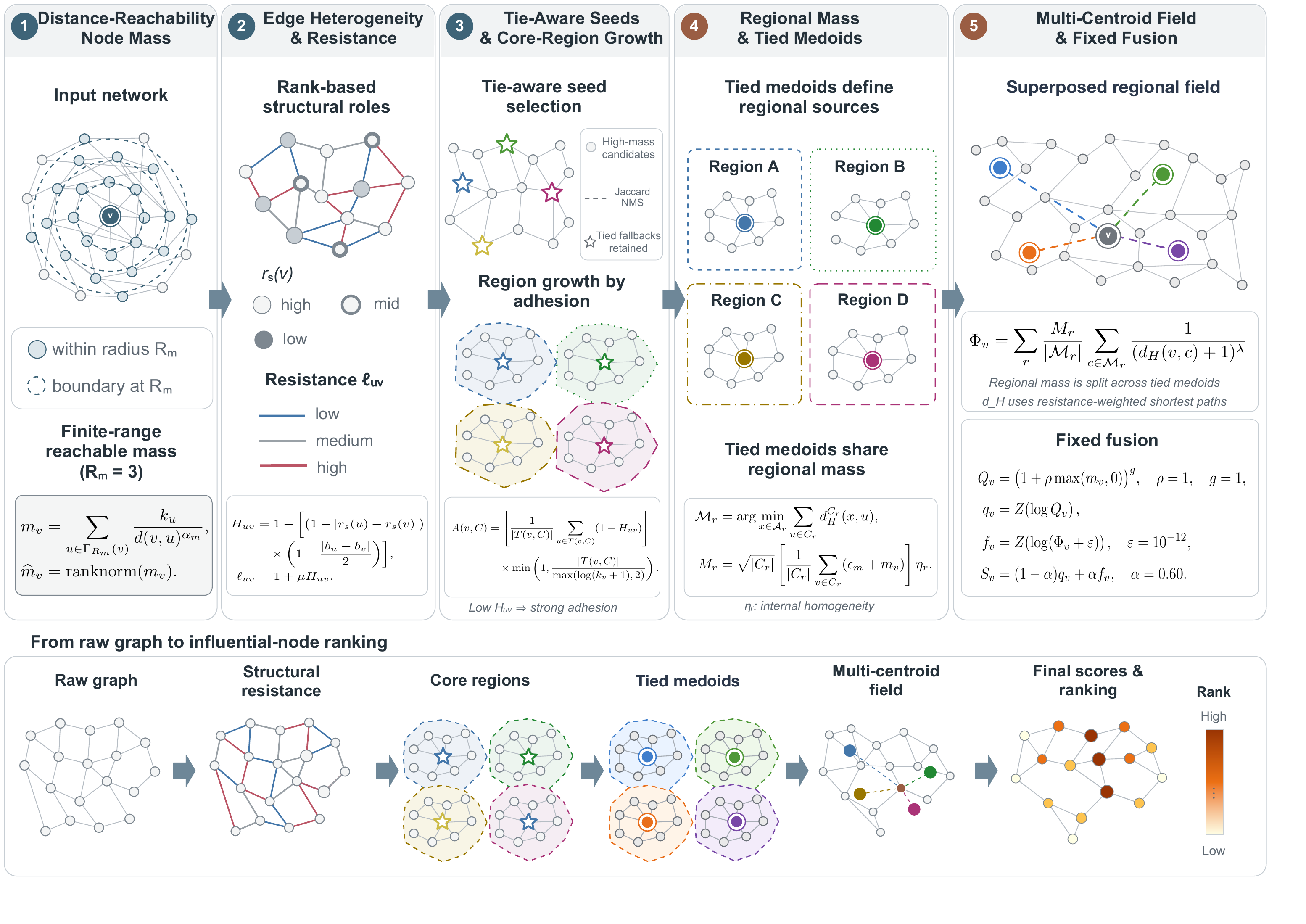}
  \caption{Conceptual workflow of H-MCGF. Tied seeds and tied medoids are handled as sets, and each region is represented by one or more equal-mass centroids.}
  \label{fig:workflow}
\end{figure}

\method{} has four stages: local-mass computation, heterogeneity-guided core-region construction, regional-source and multi-centroid field computation, and local--global score fusion. Fig.~\ref{fig:workflow} presents the overall workflow, and Algorithm~\ref{alg:ahmcgf} summarizes the main computational steps.

\subsection{DistanceReachability Node Mass}

Let the set of nodes reachable from node $v$ within three hops be
\[
  \Gamma_3(v)
  =
  \{u\in\Vset:0<d(u,v)\le3\}.
\]
The local mass of node $v$ is defined as
\begin{equation}
  m_v
  =
  \sum_{u\in\Gamma_3(v)}
  \frac{k_u}{d(v,u)^2}.
  \label{eq:dr-mass}
\end{equation}

To reduce the effect of mass scale differences across networks, we convert $m_v$ into an average-rank normalized mass:
\begin{equation}
  \widehat m_v
  =
  \ranknorm(m_v)
  \in[0,1].
  \label{eq:rank-mass}
\end{equation}
Nodes with equal mass receive the same $\widehat m_v$. Seed selection and region growth use $\widehat m_v$, whereas regional equivalent mass and the final local term use the raw mass $m_v$.

\subsection{Structural-Role Edge Heterogeneity and Impedance Distance}

Let $s_v$ denote the K-shell value of node $v$. The degree rank, shell-value rank, and degree--shell residual of a node are defined as
\begin{equation}
  \begin{aligned}
    r_k(v)
    &=
    \ranknorm\!\bigl(\log(1+k_v)\bigr),\\
    r_s(v)
    &=
    \ranknorm(s_v),\\
    b_v
    &=
    r_k(v)-r_s(v).
  \end{aligned}
  \label{eq:role-rank}
\end{equation}
where $b_v$ describes the relative deviation between a node's connection size and core level.

For edge $(u,v)$, structural-role heterogeneity is defined as
\begin{equation}
  \begin{aligned}
    H_{uv}
    =
    1
    &-
    \bigl(1-|r_s(u)-r_s(v)|\bigr)\\
    &\times
    \left(
      1-\frac{|b_u-b_v|}{2}
    \right).
  \end{aligned}
  \label{eq:heterogeneity}
\end{equation}
Because all terms are normalized, $H_{uv}\in[0,1]$. When the two endpoints have similar shell positions and degree--shell relationships, $H_{uv}$ is small; an edge crossing different structural roles has a larger $H_{uv}$.

We convert heterogeneity into an edge-impedance length:
\begin{equation}
  \ell_{uv}
  =
  1+2H_{uv}.
  \label{eq:edge-length}
\end{equation}
The shortest path obtained using $\ell_{uv}$ as the edge length is denoted by $d_H$. Thus, even if two paths have the same ordinary hop count, the path containing more highly heterogeneous edges has a larger impedance distance.

\subsection{Label-Free Seed Selection and Region Growth}

Candidate seeds must satisfy a minimum degree, high global mass, and local-mass advantage:
\begin{equation}
  \begin{aligned}
    \mathcal P
    =
    \{v\in\Vset:\;
    &k_v\ge2,\\
    &\widehat m_v
    \ge
    \operatorname{Quant}_{0.9}
    \bigl(\{\widehat m_u\}_{u\in\Vset}\bigr),\\
    &\widehat m_v
    \ge
    \frac{1}{k_v}
    \sum_{u\in\Nset(v)}
    \widehat m_u
    \}.
  \end{aligned}
  \label{eq:seed-candidate}
\end{equation}

To reduce redundant seeds in the same local core, let
\[
  \overline{\Nset}(v)
  =
  \Nset(v)\cup\{v\},
\]
and define the closed-neighborhood Jaccard similarity as
\begin{equation}
  J(u,v)
  =
  \frac{
    |\overline{\Nset}(u)
    \cap
    \overline{\Nset}(v)|
  }{
    |\overline{\Nset}(u)
    \cup
    \overline{\Nset}(v)|
  }.
  \label{eq:jaccard}
\end{equation}

Candidate nodes are prioritized lexicographically by $(\widehat m_v,k_v)$. If two candidate nodes are at most two hops apart and $J(u,v)\ge0.7$, only a candidate with strictly higher priority can suppress the lower-priority candidate. Nodes in the same priority class do not suppress one another. If a connected component retains no seed, all nodes maximizing $(\widehat m_v,k_v)$ within that component are added.

Each retained seed $\sigma_r$ initializes a region $C_r=\{\sigma_r\}$. For an unassigned node $v$ adjacent to region $C$, let
\[
  T(v,C)
  =
  \Nset(v)\cap C.
\]
The adhesion of node $v$ to region $C$ is defined as
\begin{equation}
  \begin{aligned}
    A(v,C)
    ={}&
    \frac{
      \displaystyle
      \sum_{u\in T(v,C)}
      (1-H_{uv})
    }{
      |T(v,C)|
    }\\
    &\times
    \min\!\left\{
      1,\,
      \frac{
        |T(v,C)|
      }{
        \max\{\log(k_v+1),2\}
      }
    \right\}.
  \end{aligned}
  \label{eq:adhesion}
\end{equation}
The first term measures the mean structural similarity between the node and the region, whereas the second term measures the region's connectivity support for the node.

For each unassigned node, we first retain adjacent regions satisfying $A(v,C_r)\ge0.25$ and then compare them lexicographically by
\[
  \bigl(A(v,C_r),\widehat m_{\sigma_r}\bigr)
\]
Only when a unique region attains the maximum is the node added to that region. Nodes satisfying the condition in each round are assigned simultaneously to avoid dependence on traversal order. If multiple regions are exactly tied, the node remains unassigned. Region growth continues until no new node is added.

Unassigned nodes do not contribute to regional equivalent mass, but they still receive the global field and obtain a final score.

\subsection{Tied-Centroid Sets, Equivalent Mass, and the Multi-Centroid Field}

For region $C_r$, let the centroid candidate set be $\mathcal A_r=C_r$ when $|C_r|\le300$. For larger regions, we first select nodes within the region satisfying $d(v,\sigma_r)\le2$ and sort them by $(\widehat m_v,k_v)$. The number of candidates has a soft limit of 64; if a priority tie occurs at the 64th position, all tied boundary nodes are retained.

On the region-induced subgraph, we compute medoids using the heterogeneity-based impedance distance. The optimal centroid set of a region is defined as
\begin{equation}
  \Mset_r
  =
  \underset{x\in\mathcal A_r}{\arg\min}
  \sum_{u\in C_r}
  d_H^{C_r}(x,u),
  \label{eq:medoid-set}
\end{equation}
where $d_H^{C_r}$ denotes the impedance shortest-path distance in the region-induced subgraph. If multiple candidates attain the same minimum distance sum, all of them are included in $\Mset_r$ rather than selecting one arbitrary centroid.

When $\Eset(C_r)\neq\varnothing$, the internal homogeneity of a region is defined as
\begin{equation}
  \eta_r
  =
  \frac{1}{|\Eset(C_r)|}
  \sum_{(u,v)\in\Eset(C_r)}
  (1-H_{uv}).
  \label{eq:cohesion}
\end{equation}
If $\Eset(C_r)=\varnothing$, we set $\eta_r=1$.

The regional equivalent mass is defined as
\begin{equation}
  M_r
  =
  \frac{\eta_r}{\sqrt{|C_r|}}
  \sum_{v\in C_r}
  (m_v+0.05).
  \label{eq:region-mass}
\end{equation}
Here, $\eta_r$ reduces the mass of regions with loose internal structure, while the square-root size term limits the numerical advantage of large regions.

The multi-centroid field received by node $v$ is
\begin{equation}
  \begin{aligned}
    \Phi_v
    ={}&
    \sum_r
    \frac{M_r}{|\Mset_r|}\\[-0.2ex]
    &\times
    \sum_{c\in\Mset_r}
    \frac{1}{
      \bigl(d_H(v,c)+1\bigr)^2
    }.
  \end{aligned}
  \label{eq:field}
\end{equation}
When a region has one centroid, Eq.~\eqref{eq:field} reduces to a single-centroid field. When multiple tied centroids exist, the regional mass is divided equally among them, so the total regional mass is preserved.

\subsection{Fixed-Weight Local--Global Fusion}

To reduce the scale difference between local mass and the global field, we apply a logarithmic transformation and whole-network z-score standardization, respectively:
\begin{equation}
  \begin{aligned}
    q_v
    &=
    Z\!\left(
      \log(1+m_v)
    \right),\\
    f_v
    &=
    Z\!\left(
      \log(\Phi_v+10^{-12})
    \right),\\
    S_v
    &=
    0.4q_v+0.6f_v.
  \end{aligned}
  \label{eq:score}
\end{equation}
Here, $q_v$ denotes the local reachable mass of a node, and $f_v$ denotes its global field response to multiple core regions. The node-influence ranking is obtained by sorting $S_v$ in descending order, with equal scores retained as ties.

\begin{algorithm}[!tp]
\caption{Tie-Aware H-MCGF}
\label{alg:ahmcgf}
\footnotesize
\renewcommand{\algorithmicrequire}{\textbf{Input:}}
\renewcommand{\algorithmicensure}{\textbf{Output:}}
\begin{algorithmic}[1]
\REQUIRE A simple undirected graph
$G=(\Vset,\Eset)$
\ENSURE Node scores $\{S_v\}$ and a ranking with ties

\STATE \textbf{Phase 1: Local mass and edge impedance}
\FOR{each node $v\in\Vset$}
  \STATE Obtain $\Gamma_3(v)$ by depth-limited BFS and
  compute $m_v$ using Eq.~\eqref{eq:dr-mass}
\ENDFOR
\STATE Rank-normalize $\{m_v\}$ to obtain
$\{\widehat m_v\}$
\STATE Compute $s_v$, $r_k(v)$, $r_s(v)$, and $b_v$
for all nodes
\FOR{each edge $(u,v)\in\Eset$}
  \STATE Compute $H_{uv}$ and $\ell_{uv}$
\ENDFOR

\STATE \textbf{Phase 2: Seed selection and region growth}
\STATE Generate candidate set $\mathcal P$ using
Eq.~\eqref{eq:seed-candidate}
\STATE Group $\mathcal P$ into descending
$(\widehat m_v,k_v)$ priority classes
\STATE $\mathcal S\gets\varnothing$
\FOR{each priority class $\mathcal P_i$}
  \STATE Retain all $v\in\mathcal P_i$ for which no
  $u\in\mathcal S$ satisfies
  $d(u,v)\le2$ and $J(u,v)\ge0.7$
  \STATE Add all retained nodes to $\mathcal S$
  simultaneously
\ENDFOR
\FOR{each component containing no seed}
  \STATE Add all nodes maximizing
  $(\widehat m_v,k_v)$ in that component
\ENDFOR
\STATE Initialize
$C_r\gets\{\sigma_r\}$ for each $\sigma_r\in\mathcal S$
\STATE $\mathcal U\gets\Vset\setminus\mathcal S$

\REPEAT
  \STATE $\mathcal B\gets\varnothing$
  \FOR{each $v\in\mathcal U$ adjacent to existing regions}
    \STATE
    $\mathcal R_v\gets
    \{r:A(v,C_r)\ge0.25\}$
    over all adjacent regions
    \IF{$\mathcal R_v\neq\varnothing$}
      \STATE Find the lexicographic maximizers of
      $(A(v,C_r),\widehat m_{\sigma_r})$
      over $r\in\mathcal R_v$
      \IF{the maximizer is a unique region $r^*$}
        \STATE $\mathcal B\gets
        \mathcal B\cup\{(v,r^*)\}$
      \ENDIF
    \ENDIF
  \ENDFOR
  \STATE Apply all assignments in $\mathcal B$
  simultaneously and update $\mathcal U$
\UNTIL{$\mathcal B=\varnothing$}

\STATE \textbf{Phase 3: Regional sources and field accumulation}
\FOR{each region $C_r$}
  \IF{$|C_r|\le300$}
    \STATE $\mathcal A_r\gets C_r$
  \ELSE
    \STATE Build $\mathcal A_r$ from two-hop nodes of
    $\sigma_r$ with the tie-preserving soft limit of 64
  \ENDIF
  \STATE Evaluate
  $\sum_{u\in C_r}d_H^{C_r}(x,u)$
  for all $x\in\mathcal A_r$ by Dijkstra
  \STATE Set $\Mset_r$ to all minimizers in
  Eq.~\eqref{eq:medoid-set}
  \STATE Compute $\eta_r$ and $M_r$ using
  Eqs.~\eqref{eq:cohesion} and~\eqref{eq:region-mass}
\ENDFOR

\STATE $\Phi_v\gets0$ for all $v\in\Vset$
\FOR{each region $C_r$ and each $c\in\Mset_r$}
  \STATE Run Dijkstra from $c$ to obtain
  $d_H(v,c)$ for all $v\in\Vset$
  \STATE Accumulate the contribution of $(C_r,c)$
  into $\{\Phi_v\}$ according to Eq.~\eqref{eq:field}
\ENDFOR

\STATE \textbf{Phase 4: Fixed score fusion}
\STATE Compute $q_v$, $f_v$, and
$S_v=0.4q_v+0.6f_v$ using Eq.~\eqref{eq:score}
for all $v\in\Vset$
\RETURN Nodes sorted by decreasing $S_v$,
with ties retained
\end{algorithmic}
\end{algorithm}

\subsection{Computational Complexity}

The worst-case complexity of the three-hop truncated BFS is $O(n(n+m))$. The node-role quantities and edge lengths required for edge heterogeneity can be computed in $O(n+m)$ time.

For region $C_r$, let its internal edge set be $\Eset_r$, and define
\begin{equation*}
  \begin{aligned}
    T_r
    &=
    |\mathcal A_r|
    \bigl(
      |\Eset_r|
      +
      |C_r|\log|C_r|
    \bigr),\\
    K_c
    &=
    \sum_r|\Mset_r|.
  \end{aligned}
\end{equation*}
Here, $T_r$ denotes the centroid-candidate search cost for region $C_r$, and $K_c$ is the total number of centroids across all regions. The dominant complexity of the method is
\begin{equation*}
  \begin{aligned}
    O\biggl(
      &n(n+m)
      +
      \sum_r T_r\\
      &+
      K_c(m+n\log n)
    \biggr).
  \end{aligned}
\end{equation*}
The first term arises from local reachable mass, the second from regional centroid search, and the last from impedance shortest paths from each centroid to all nodes. The additional cost of candidate-seed suppression depends on the number of candidates and the implementation of closed-neighborhood comparisons. Thus, the main computational costs of H-MCGF are centroid search and global-field computation.

\section{Experimental Settings and Results}
\label{sec:experimental-results}

\subsection{Experimental Settings}
\label{sec:experiments}

We evaluate the single-source spreading-influence ranking performance of H-MCGF on 15 empirical networks covering social interaction, infrastructure, transportation, communication, biological, and academic-collaboration systems. Retweet, Twitter-Copen, Bio-Yeast, Power-BCSPWR09, Euroroad, 1138-bus, Minnesota Road, OpenFlights, and Advogato are obtained from Network Repository or its Matrix Market versions \citep{rossi2015networkrepository}. P2P-Gnutella08, Wiki-Vote, CA-HepTh, and Oregon-1 AS are from Stanford SNAP \citep{leskovec2014snap}. Power Grid and Router are from the western United States power-grid data and the Rocketfuel project, respectively \citep{watts1998collective,spring2002rocketfuel}. All networks are converted into simple, undirected, unweighted graphs. Table~\ref{tab:datasets} reports the statistics after preprocessing. Cross-network summaries use equal-weight macro-averaging, and network categories are not used for parameter selection.
\begin{table}[!htbp]
\caption{Core score definitions of the nine baselines used in the experiments. $k_i$, $s_i$, $c_i$, and $d(i,j)$ denote degree, shell value, local clustering coefficient, and ordinary shortest-path distance, respectively.}
\label{tab:baseline-formulas}
\centering
\footnotesize
\setlength{\tabcolsep}{3.2pt}
\renewcommand{\arraystretch}{1.20}
\begin{tabularx}{\linewidth}{@{}>{\raggedright\arraybackslash}p{0.17\linewidth}
  >{\raggedright\arraybackslash}p{0.202\linewidth}
  >{\raggedright\arraybackslash}X
  >{\raggedright\arraybackslash}p{0.19\linewidth}@{}}
\toprule
Method & Main structural information & Core formula used in the experiments & Interaction range\\
\midrule
DC & One-hop connectivity & $C_i^{\mathrm{DC}}=k_i/(n-1)$ & One hop\\
Ks & K-shell core level & $C_i^{\mathrm{Ks}}=s_i$ & Whole-graph recursive peeling\\
ClusterRank & Neighbor degree and local clustering & $C_i^{\mathrm{CR}}=10^{-c_i}\sum_{j\in\Nset(i)}(k_j+1)$ & One hop\\
HIndex & Neighbor-degree sequence & $C_i^{\mathrm{H}}=\max\{h:|\{j\in\Nset(i):k_j\ge h\}|\ge h\}$ & One hop\\
LFIC & Fuzzy-weighted distance layers & $C_i^{\mathrm{LFIC}}=-\sum_{r=1}^{L_i}p_{ir}\ln(p_{ir})/r^2$ & $L_i=\lceil e_i/2\rceil$\\
KShellGravity & Shell-value mass and ordinary distance & $C_i^{\mathrm{KSG}}=\sum_{0<d(i,j)\le 3}s_i s_j/d(i,j)^2$ & Three hops\\
DegreeGravityField & Degree mass and ordinary distance & $C_i^{\mathrm{DGF}}=\sum_{0<d(i,j)\le 3}k_i k_j/d(i,j)^2$ & Three hops\\
NPGC & Latent neighborhood edge weights and node mass & $C_i^{\mathrm{NPGC}}=\sum_{0<d(i,j)\le 2}q_iq_j/d(i,j)^2$ & Two hops\\
GBED & Directional effective distance and box coverage & $C_i^{\mathrm{GBED}}=\sum_{j\in\Nset(i)}g_j,$\newline $g_i=\sum_{0<\delta(i,j)\le b_i}k_i k_j/\delta(i,j)^2$ & $b_i=\lceil\max_j\delta(i,j)/2\rceil$\\
\bottomrule
\end{tabularx}
\par\smallskip\parbox{\linewidth}{\footnotesize\raggedright Note: $e_i$ is the eccentricity of node $i$; $p_{ir}=\bigl[n_{ir}\exp(-r^2/L_i^2)/\sum_{t=1}^{L_i}n_{it}\exp(-t^2/L_i^2)\bigr]/\mathrm e$, where $n_{ir}$ is the number of nodes in the $r$th distance layer. In NPGC, $q_i=k_i\sum_{j\in\Nset(i)}a_j$, $a_j=\sum_{u\in\Nset(j)}w_{ju}$, and $w_{ij}=(k_i/K_i+k_j/K_j)\ln(|B_i\cup B_j|/2)$, where $B_i=\Nset(i)\cup\{i\}$ and $K_i=\sum_{u\in B_i}k_u$. In GBED, $\delta(i,j)$ is the effective shortest-path distance induced by the directed edge length $1-\log_2(1/k_u)$.}
\end{table}
\begin{table}[!htbp]
\caption{Statistics of the experimental networks after preprocessing. $C$ is the average clustering coefficient.}
\label{tab:datasets}
\centering
\footnotesize
\begingroup
\renewcommand{\arraystretch}{1.18}
\begin{tabular*}{\linewidth}{@{\extracolsep{\fill}}lrrrr@{}}
\toprule
Dataset & $n$ & $m$ & $\langle k\rangle$ & $C$\\
\midrule
Retweet & 96 & 117 & 2.438 & 0.061\\
Twitter-Copen & 761 & 1029 & 2.704 & 0.076\\
Bio-Yeast & 1458 & 1948 & 2.672 & 0.071\\
Power-BCSPWR09 & 1723 & 2394 & 2.779 & 0.076\\
Euroroad & 1039 & 1305 & 2.512 & 0.019\\
1138-bus & 1138 & 1458 & 2.562 & 0.087\\
Minnesota Road & 2640 & 3302 & 2.502 & 0.016\\
OpenFlights & 2905 & 15645 & 10.771 & 0.456\\
Power Grid & 4941 & 6594 & 2.669 & 0.080\\
Router & 5022 & 6258 & 2.492 & 0.012\\
Advogato & 5042 & 39227 & 15.560 & 0.253\\
P2P-Gnutella08 & 6299 & 20776 & 6.597 & 0.011\\
Wiki-Vote & 7066 & 100736 & 28.513 & 0.142\\
CA-HepTh & 8638 & 24806 & 5.743 & 0.482\\
Oregon-1 AS & 10670 & 22002 & 4.124 & 0.297\\
\bottomrule
\end{tabular*}
\endgroup
\end{table}

The comparison methods include DC, Ks, ClusterRank, HIndex, LFIC, KShellGravity (KSG), DegreeGravityField (DGF), NPGC, and GBED; their core definitions are given in Table~\ref{tab:baseline-formulas}. H-MCGF uses the same configuration on all networks: $R_m=3$, $\alpha_m=2$, $q_s=0.9$, $\theta_A=0.25$, $\mu=2$, $\lambda=2$, $\tau_{\mathrm{nms}}=0.7$, and $\epsilon_m=0.05$, with a fixed fusion weight of $\alpha=0.60$. We do not tune parameters for individual networks or search over a range of fusion weights.

The SIR reference ranking is generated from the mean final outbreak size when each node is used separately as the unique initial infected seed. The recovery probability is fixed at $\gamma=0.5$. The spreading threshold is estimated using the non-backtracking matrix as $\beta_c=1/\rho(B)$, and the infection probability is set to
\[
  \beta=\min\!\left(0.95,\max(0,\kappa\beta_c)\right),
\]
where the transmission-rate factor is selected from
\[
  \kappa\in\{1.0,1.1,1.2,1.3,1.5,1.75,2.0\}.
\]

\begin{figure}[!htbp]
  \centering
  \includegraphics[width=0.68\linewidth]{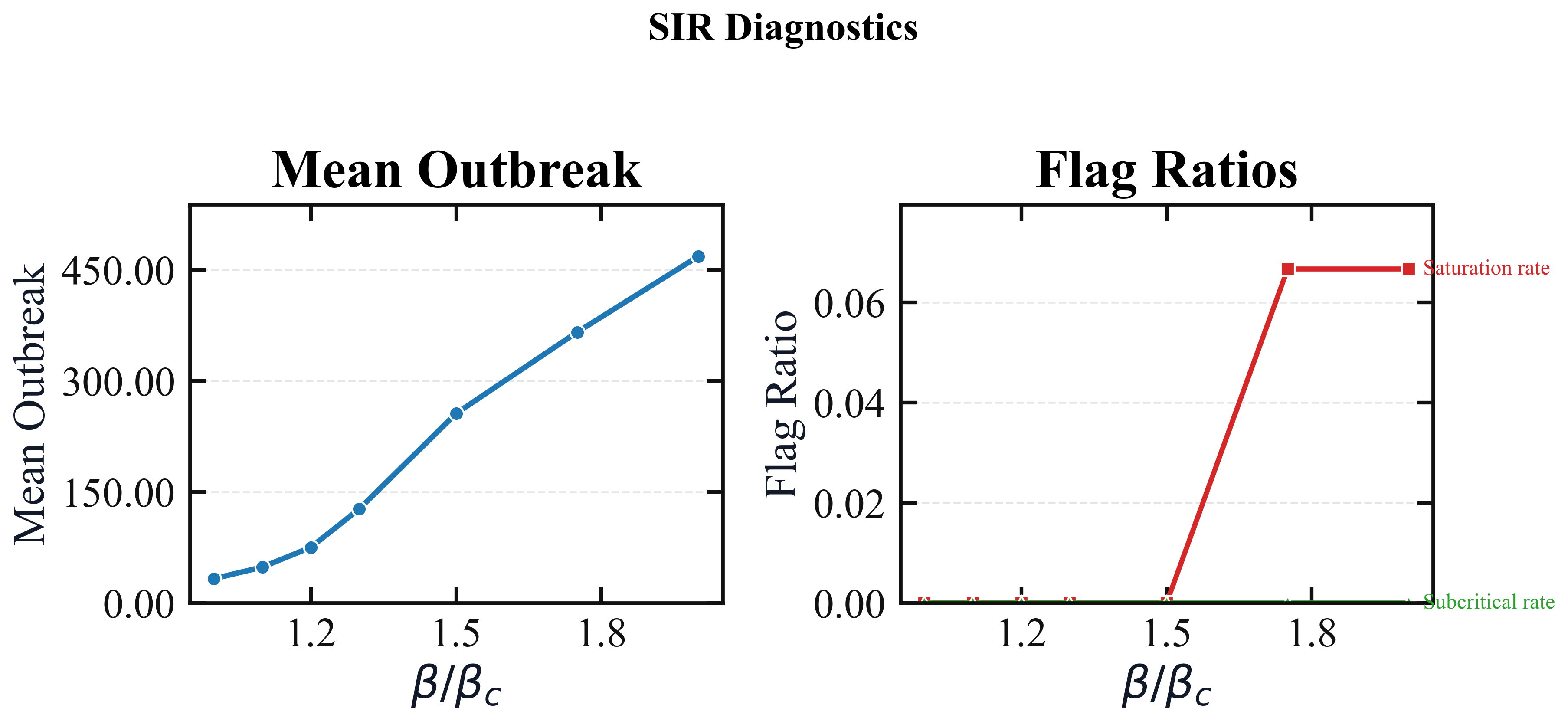}
  \caption{SIR spreading-state diagnostics under different transmission-rate factors. The curves show the mean final outbreak size over 15 networks, and the marker proportions show the fractions of networks classified as subcritical or saturated under each factor.}
  \label{fig:sir-diagnostics}
\end{figure}

To confirm the actual spreading states covered by these transmission-rate settings, Fig.~\ref{fig:sir-diagnostics} presents SIR spreading diagnostics for different $\kappa$. As $\kappa$ increases from 1.0 to 2.0, the cross-network mean final outbreak size increases from 32.86 to 468.13. No subcritical indicator occurs for any transmission-rate factor. Saturation indicators occur only at $\kappa=1.75$ and $2.0$, both on Minnesota Road; at $\kappa=2.0$, the infection probability on this network also reaches the upper truncation at $\beta=0.95$. The selected transmission rates mainly cover the range from near-threshold to supercritical spreading, with only limited saturation at the highest transmission-rate settings.

\FloatBarrier
Each network--transmission-rate combination uses the random-seed set $\{42,3407,2026,\ldots,2033\}$ with 10 random repetitions. Depending on network size, each initial node is simulated independently 3000, 1800, or 900 times under each random seed. This produces 105 evaluation settings from 15 networks and seven transmission-rate factors. The primary metric is tie-aware Kendall $\tau_b$ \citep{kendall1938tau}; auxiliary metrics include Spearman $\rho$, monotonicity, Top-$k$ overlap, Top-$k$ imprecision, and rank-percentile $R^2$, MSE, RMSE, and MAE. Top-$k$ metrics are equally aggregated over $k\in\{10,20,50,100,1\%,5\%,10\%,20\%\}$. Rank errors measure only the percentile deviation between the predicted and SIR rankings and do not represent regression predictions of the raw number of infected nodes.

\subsection{Cross-Network Ranking Performance}
\label{sec:results}

\begin{figure}[!htbp]
  \centering
  \includegraphics[width=0.93\textwidth]{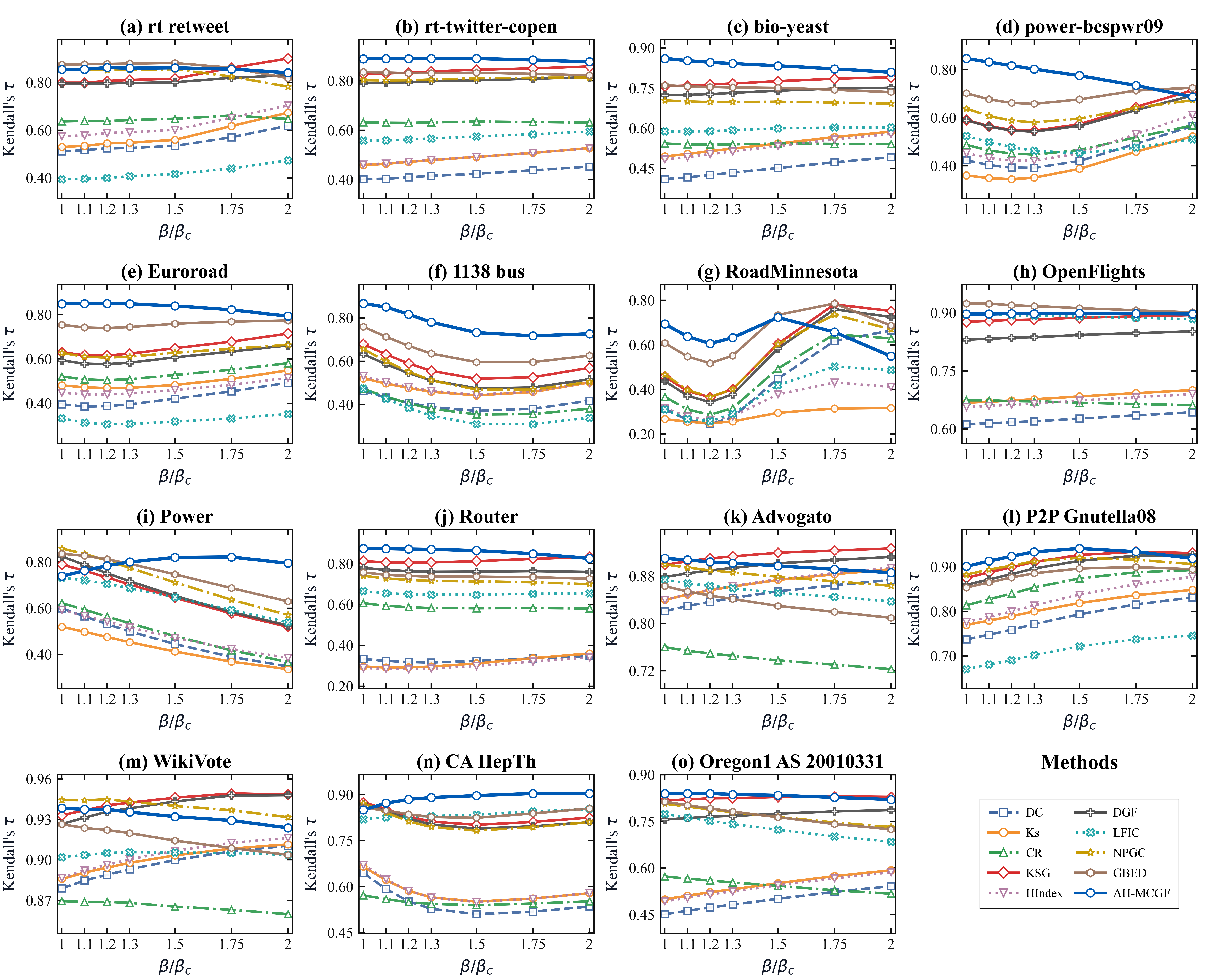}
  \caption{Kendall $\tau_b$ as a function of the transmission-rate factor $\kappa$ on 15 networks. When the upper truncation of the infection probability is not triggered, $\kappa=\beta/\beta_c$. The final panel gives the common legend.}
  \label{fig:dataset-kendall}
\end{figure}

Table~\ref{tab:overall} first reports the mean Kendall $\tau_b$ for each network across the seven transmission-rate factors, and Fig.~\ref{fig:dataset-kendall} further shows the variation at each factor.

\begin{table}[!htbp]
\caption{Mean Kendall $\tau_b$ for each network across the seven transmission-rate factors. CR, HI, KSG, and DGF denote ClusterRank, HIndex, KShellGravity, and DegreeGravityField, respectively; boldface indicates the best result for each network.}
\label{tab:overall}
\centering
\footnotesize
\begingroup
\setlength{\tabcolsep}{3.0pt}
\begin{tabular*}{\textwidth}{@{\extracolsep{\fill}}lrrrrrrrrrr@{}}
\toprule
Network & DC & Ks & CR & HI & LFIC & KSG & DGF & NPGC & GBED & H-MCGF\\
\midrule
Retweet              & 0.5431 & 0.5724 & 0.6447 & 0.6129 & 0.4187 & 0.8274 & 0.8048 & 0.8397 & \textbf{0.8668} & 0.8556\\
Twitter-Copen        & 0.4210 & 0.4862 & 0.6319 & 0.4871 & 0.5716 & 0.8400 & 0.8002 & 0.8067 & 0.8306 & \textbf{0.8870}\\
Bio-Yeast            & 0.4428 & 0.5333 & 0.5408 & 0.5231 & 0.5948 & 0.7716 & 0.7358 & 0.6985 & 0.7508 & \textbf{0.8386}\\
Power-BCSPWR09       & 0.4410 & 0.3960 & 0.4857 & 0.4749 & 0.4858 & 0.5974 & 0.5900 & 0.6176 & 0.6871 & \textbf{0.7843}\\
Euroroad             & 0.4191 & 0.4907 & 0.5290 & 0.4617 & 0.3232 & 0.6469 & 0.6049 & 0.6276 & 0.7544 & \textbf{0.8357}\\
1138-bus             & 0.4088 & 0.4795 & 0.3981 & 0.4838 & 0.3702 & 0.5817 & 0.5353 & 0.5377 & 0.6569 & \textbf{0.7845}\\
Minnesota Road       & 0.4037 & 0.2795 & 0.4358 & 0.3367 & 0.3627 & 0.5364 & 0.5142 & 0.5203 & 0.6330 & \textbf{0.6425}\\
OpenFlights          & 0.6240 & 0.6806 & 0.6692 & 0.6699 & 0.8916 & 0.8849 & 0.8400 & 0.8981 & \textbf{0.9152} & 0.8979\\
Power Grid           & 0.4829 & 0.4379 & 0.5117 & 0.5003 & 0.6611 & 0.6761 & 0.6925 & 0.7425 & 0.7621 & \textbf{0.7894}\\
Router               & 0.3284 & 0.3122 & 0.5878 & 0.3007 & 0.6532 & 0.8138 & 0.7648 & 0.7177 & 0.7389 & \textbf{0.8606}\\
Advogato             & 0.8461 & 0.8651 & 0.7427 & 0.8663 & 0.8570 & \textbf{0.9139} & 0.8955 & 0.8835 & 0.8378 & 0.8998\\
P2P-Gnutella08       & 0.7795 & 0.8061 & 0.8557 & 0.8220 & 0.7071 & 0.9092 & 0.8966 & 0.9049 & 0.8816 & \textbf{0.9237}\\
Wiki-Vote            & 0.8946 & 0.8988 & 0.8663 & 0.9016 & 0.9045 & \textbf{0.9424} & 0.9387 & 0.9407 & 0.9170 & 0.9334\\
CA-HepTh             & 0.5549 & 0.5903 & 0.5520 & 0.5915 & 0.8343 & 0.8299 & 0.8202 & 0.8158 & 0.8414 & \textbf{0.8862}\\
Oregon-1 AS          & 0.4906 & 0.5402 & 0.5486 & 0.5334 & 0.7341 & 0.8250 & 0.7704 & 0.7736 & 0.7741 & \textbf{0.8339}\\
\midrule
Mean                 & 0.5387 & 0.5579 & 0.6000 & 0.5711 & 0.6247 & 0.7731 & 0.7469 & 0.7550 & 0.7898 & \textbf{0.8435}\\
\bottomrule
\end{tabular*}
\endgroup
\end{table}

H-MCGF achieves a cross-network mean Kendall $\tau_b$ of 0.8435, a relative improvement of 6.8\% over 0.7898 for the second-best method, GBED. Based on network-level means, H-MCGF ranks first on 11 of the 15 networks and is among the top three on 14 networks. Among the 11 winning networks, the largest relative improvements occur on 1138-bus, Power-BCSPWR09, and Euroroad, at 19.4\%, 14.1\%, and 10.8\%, respectively. These larger gains mainly occur on sparse transportation and infrastructure networks.

H-MCGF does not rank first on Retweet, OpenFlights, Advogato, or Wiki-Vote. Its mean gap from the best baseline on these four networks is approximately 1.4\%, indicating stable boundary cases for the method, although the overall gap is limited. Some curves in Fig.~\ref{fig:dataset-kendall} cross as the transmission rate changes; overall, H-MCGF maintains an advantage over a relatively broad transmission-rate range.

\subsection{Overall Metrics, Transmission-Rate Robustness, and Rank-Percentile Calibration}
\label{sec:robustness}

Table~\ref{tab:rank-regression} summarizes overall ranking, top-ranked-node identification, and rank-percentile errors over the 105 network--transmission-rate settings.

\begin{table}[!htbp]
\caption{Overall ranking, Top-$k$ identification, and rank-percentile calibration over 105 network--transmission-rate settings. All settings are equally weighted; arrows indicate the preferred direction.}
\label{tab:rank-regression}
\centering
\footnotesize
\begingroup
\setlength{\tabcolsep}{3.1pt}
\begin{tabular*}{\textwidth}{@{\extracolsep{\fill}}lrrrrrrrrr@{}}
\toprule
Method & $\tau_b\uparrow$ & $\rho\uparrow$ & Mon.$\uparrow$ & Ov.$\uparrow$ & Imp.$\downarrow$ & $R^2\uparrow$ & MSE$\downarrow$ & RMSE$\downarrow$ & MAE$\downarrow$\\
\midrule
DC      & 0.5387 & 0.6578 & 0.0010 & 0.5929 & 0.1351 & 0.3575 & 0.0535 & 0.2197 & 0.1701\\
Ks      & 0.5579 & 0.6613 & 0.0001 & 0.3729 & 0.2415 & 0.4285 & 0.0476 & 0.2076 & 0.1642\\
CR      & 0.6000 & 0.7546 & 0.1166 & 0.6674 & 0.0841 & 0.5103 & 0.0408 & 0.1926 & 0.1429\\
HI      & 0.5711 & 0.6774 & 0.0003 & 0.6348 & 0.1135 & 0.4356 & 0.0470 & 0.2059 & 0.1607\\
LFIC    & 0.6247 & 0.7618 & 0.6573 & 0.5981 & 0.1536 & 0.5235 & 0.0397 & 0.1789 & 0.1324\\
KSG     & 0.7731 & 0.9017 & 0.4365 & 0.7389 & 0.0658 & 0.8035 & 0.0164 & 0.1119 & 0.0822\\
DGF     & 0.7469 & 0.8861 & 0.5341 & 0.7275 & 0.0570 & 0.7723 & 0.0190 & 0.1231 & 0.0911\\
NPGC    & 0.7550 & 0.8952 & 0.6654 & 0.7401 & 0.0534 & 0.7905 & 0.0175 & 0.1166 & 0.0876\\
GBED    & 0.7898 & 0.9271 & \textbf{0.6666} & 0.7641 & 0.0401 & 0.8541 & 0.0122 & 0.1016 & 0.0756\\
H-MCGF & \textbf{0.8435} & \textbf{0.9569} & 0.6647 & \textbf{0.7708} & \textbf{0.0298} & \textbf{0.9138} & \textbf{0.0072} & \textbf{0.0768} & \textbf{0.0556}\\
\bottomrule
\end{tabular*}
\endgroup
\par\smallskip\parbox{\linewidth}{\footnotesize\raggedright Note: Mon., Ov., and Imp. denote monotonicity, Top-$k$ overlap, and Top-$k$ imprecision, respectively.}
\end{table}

For the full-ranking metric, the standard deviation of H-MCGF's Kendall $\tau_b$ over the 105 settings is 0.0760, which is 19.2\% lower than GBED's 0.0941. This indicates that H-MCGF not only achieves higher mean ranking agreement but also exhibits smaller performance variation across network--transmission-rate settings.

Top-ranked-node identification requires distinguishing two metrics. H-MCGF has a mean Top-$k$ overlap of 0.7708, only 0.9\% higher than GBED's 0.7641, indicating that the top-node sets recovered by the two methods are similar. Its Top-$k$ imprecision decreases from 0.0401 for GBED to 0.0298, a relative reduction of 25.7\%. Thus, H-MCGF has only a small advantage in top-node-set overlap but a lower influence deviation between the selected top nodes and the SIR results.

\begin{figure}[!htbp]
  \centering
  \begin{minipage}[c]{0.86\textwidth}
    \centering
    \subfloat[Cross-network mean Kendall~$\tau_b$.\label{fig:aggregate-kendall}]{%
      \includegraphics[width=0.327\linewidth]{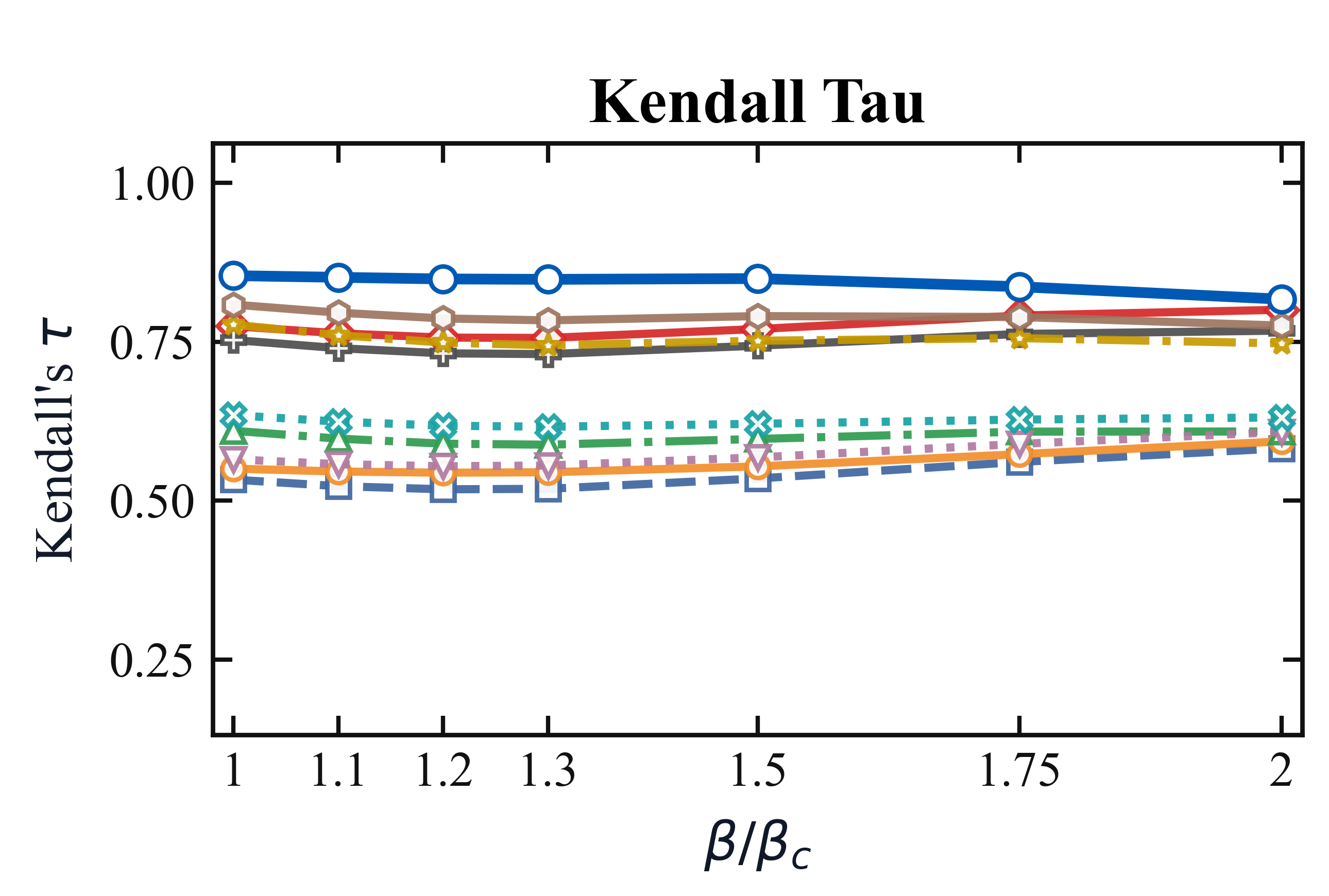}}
    \hfill
    \subfloat[Top-$k$ overlap.\label{fig:aggregate-overlap}]{%
      \includegraphics[width=0.327\linewidth]{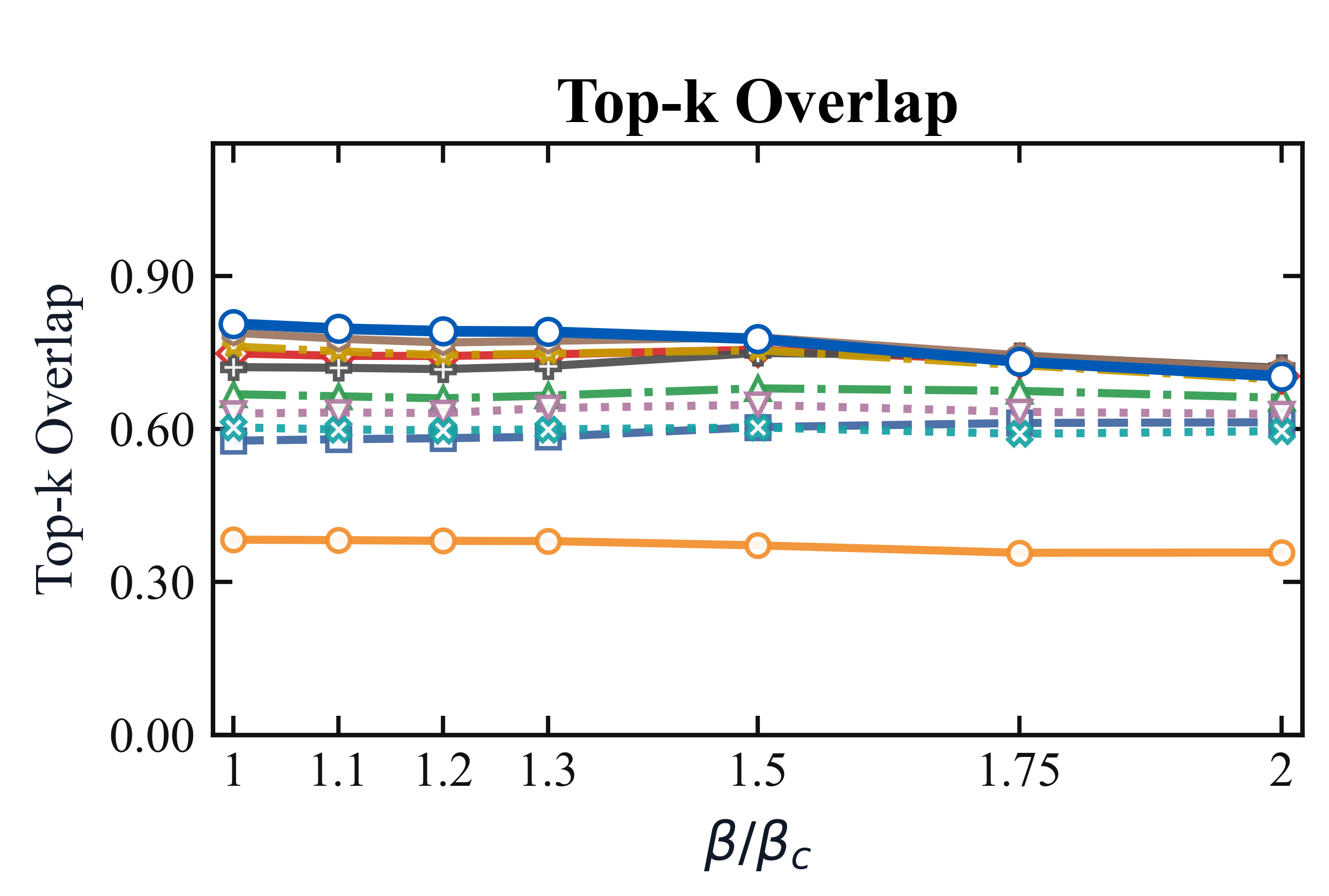}}
    \hfill
    \subfloat[Top-$k$ imprecision.\label{fig:aggregate-imprecision}]{%
      \includegraphics[width=0.327\linewidth]{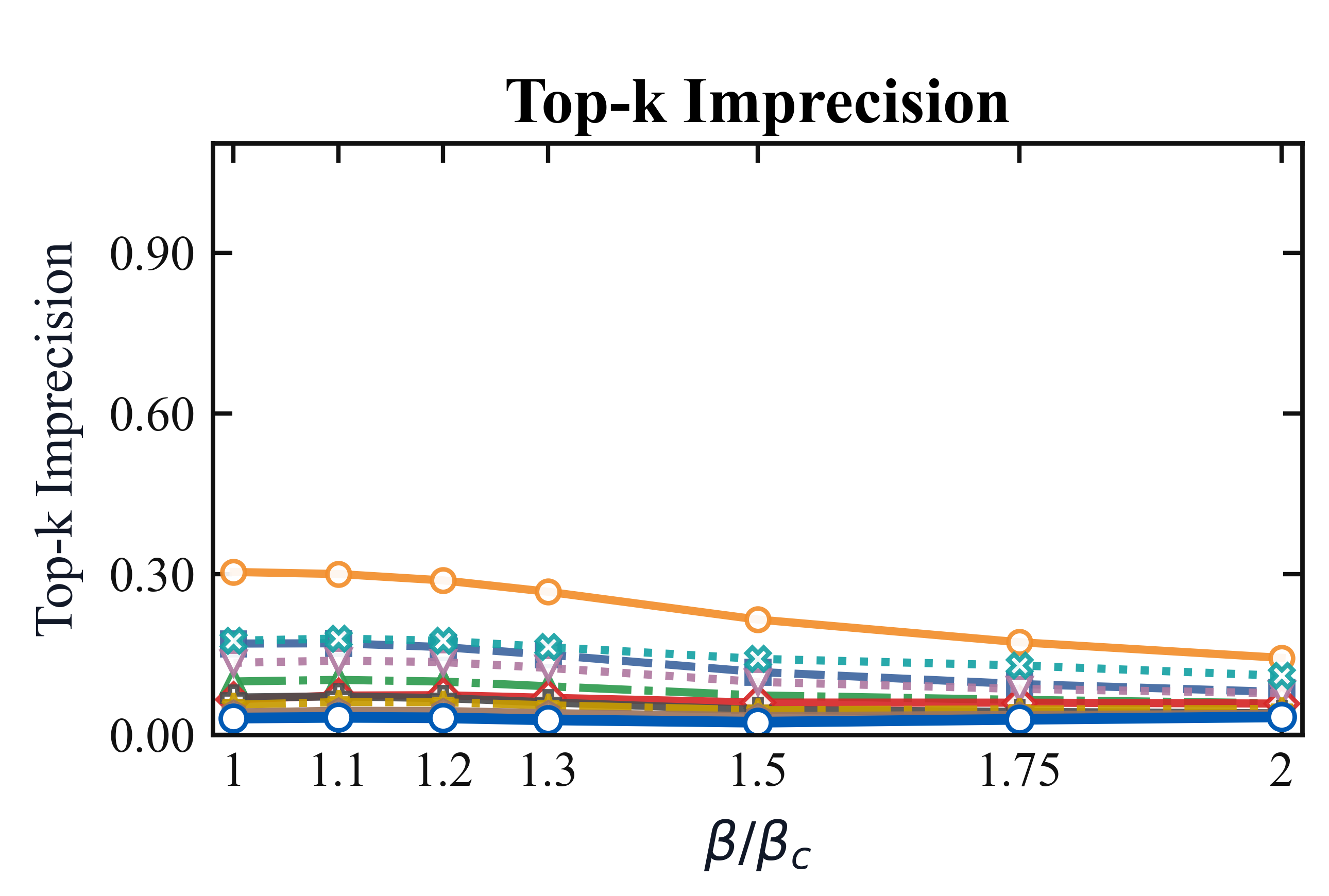}}
  \end{minipage}
  \hfill
  \begin{minipage}[c]{0.13\textwidth}
    \centering
    \includegraphics[width=\linewidth]{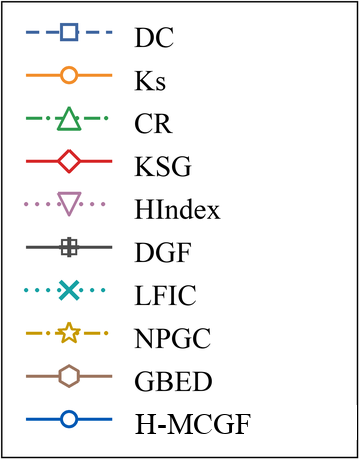}
  \end{minipage}
  \caption{Cross-network ranking results for the seven transmission-rate factors. Each point is an equal-weight macro-average over 15 networks.}
  \label{fig:aggregate-ranking}
\end{figure}

Figure~\ref{fig:aggregate-ranking} shows the cross-network macro-averages for different transmission-rate factors. As $\kappa$ increases from 1.0 to 2.0, H-MCGF's Kendall $\tau_b$ values are 0.8539, 0.8513, 0.8487, 0.8481, 0.8493, 0.8365, and 0.8169, all higher than those of GBED. The first-to-last value decreases by approximately 4.3\%, indicating consistent relative superiority, while absolute ranking agreement remains affected by the spreading state.

\label{sec:rank-calibration}

The error metrics in Table~\ref{tab:rank-regression} compare the node-wise percentile positions in the predicted and SIR rankings. H-MCGF achieves an $R^2$ of 0.9138, a relative improvement of 7.0\% over GBED's 0.8541; MSE, RMSE, and MAE are reduced by 41.0\%, 24.4\%, and 26.5\%, respectively. The MAE is 0.0556, meaning that the predicted and SIR rankings differ by approximately 5.56 percentile points on average.

\begin{figure}[!htbp]
  \centering
  \subfloat[Rank-percentile $R^2$.\label{fig:calibration-r2}]{%
    \includegraphics[width=0.48\linewidth]{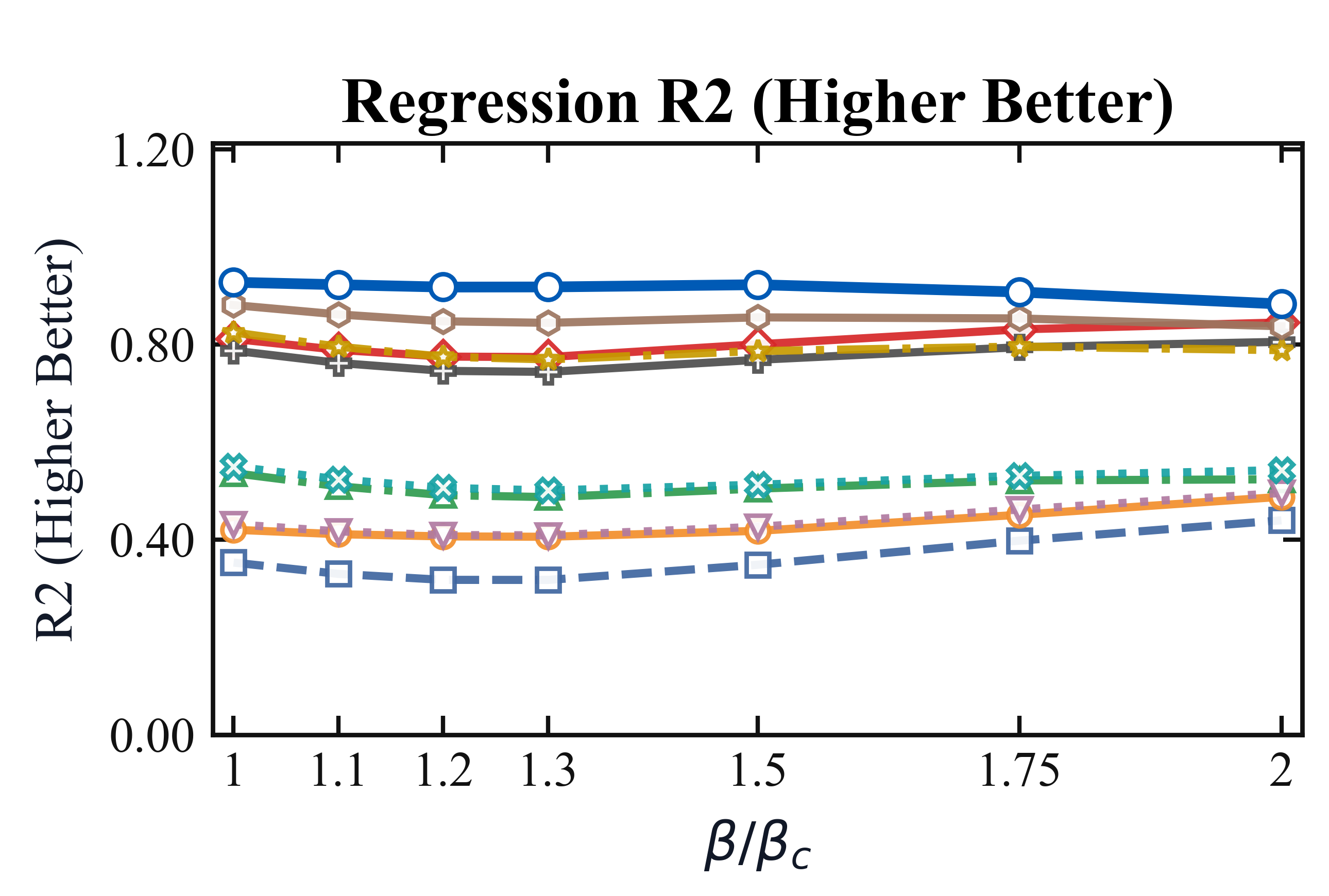}}
  \hfill
  \subfloat[Rank-percentile RMSE.\label{fig:calibration-rmse}]{%
    \includegraphics[width=0.48\linewidth]{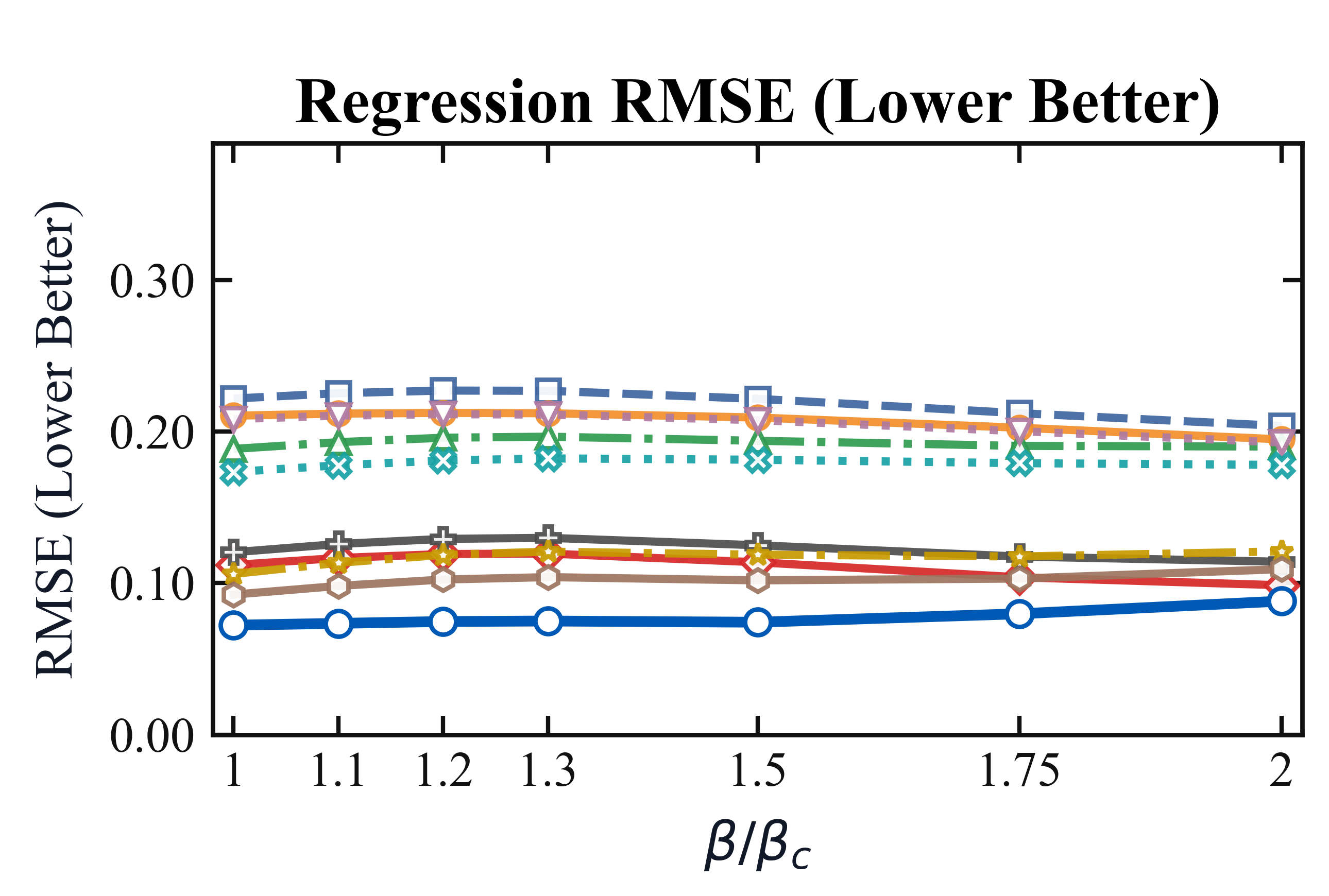}}
  \vspace{-0.2em}
  \makebox[\linewidth][c]{%
    \includegraphics[width=0.98\linewidth]{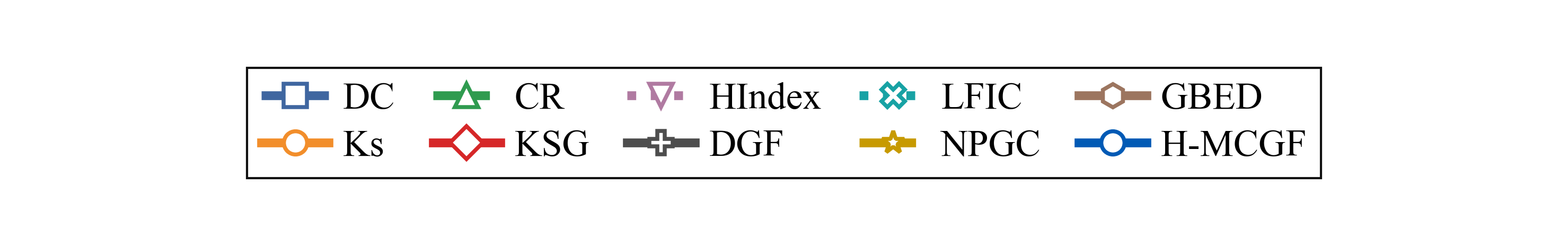}}
  \caption{Rank-percentile calibration results for the seven transmission-rate factors. Line styles and markers are consistent with those in Fig.~\ref{fig:aggregate-ranking}.}
  \label{fig:calibration-beta}
\end{figure}

Figure~\ref{fig:calibration-beta} shows that H-MCGF ranks first in cross-network mean $R^2$ and RMSE for all seven transmission-rate factors. Its $R^2$ decreases from 0.9273 at $\kappa=1.0$ to 0.8826 at $\kappa=2.0$, whereas RMSE increases from 0.0723 to 0.0881. At $\kappa=2.0$, H-MCGF's $R^2$ remains 0.0385 higher than GBED's and its RMSE is 0.0116 lower. The median $R^2$ over the 105 settings is 0.9345, with an interquartile range of $[0.9125,0.9678]$. Based on network-level means, H-MCGF achieves the highest $R^2$ on 11 of the 15 networks; the networks it does not win coincide with the boundary networks in the main Kendall experiment.

\subsection{Component Ablation}
\label{sec:ablation}

\begin{figure}[!htbp]
  \centering
  \subfloat[Macro-average over 105 network--transmission-rate settings.\label{fig:ablation-overall}]{%
    \includegraphics[width=0.48\textwidth]{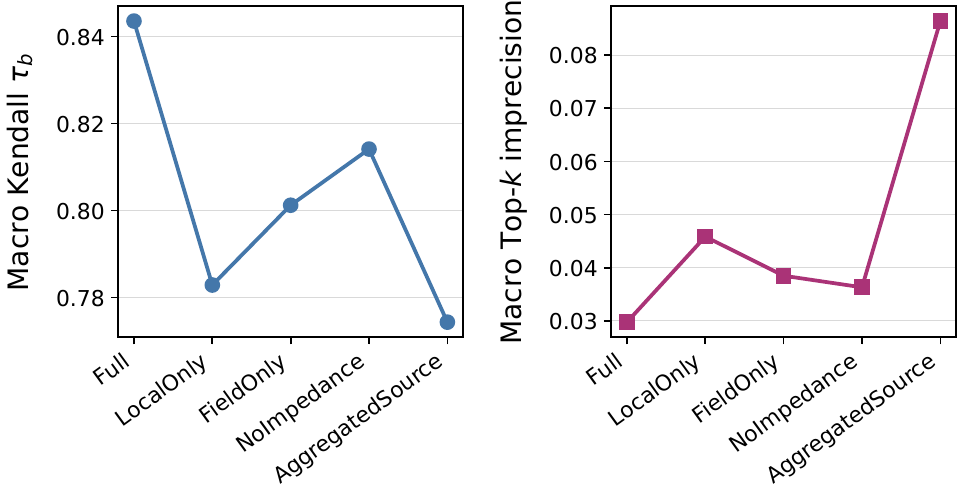}}
  \hfill
  \subfloat[Macro-average curves for different transmission-rate factors.\label{fig:ablation-by-kappa}]{%
    \includegraphics[width=0.48\textwidth]{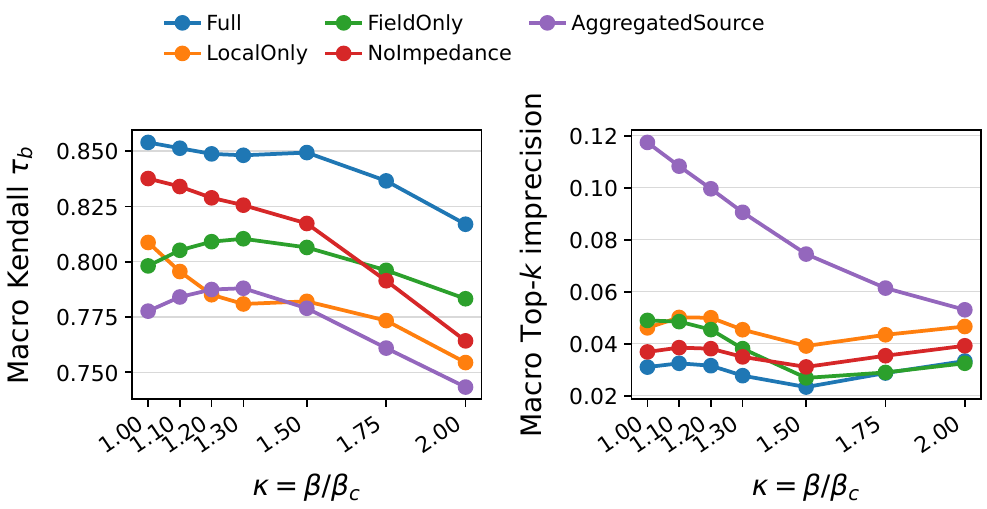}}
  \caption{Component ablation results for H-MCGF.}
  \label{fig:ablation}
\end{figure}

To examine the roles of local mass, the global field, heterogeneity-based impedance, and regional mass-source representation, we conduct component ablations on the same 15 networks, seven transmission-rate factors, and SIR reference rankings. Full denotes the complete model; LocalOnly and FieldOnly retain only the local-mass and multi-centroid-field terms, respectively; NoImpedance replaces the heterogeneity-based impedance distance with the ordinary unweighted shortest-path distance; and AggregatedSource merges multiple regional centroids into a single equivalent mass source. All variants use the fixed weight $\alpha=0.60$ without additional tuning. As shown in Fig.~\ref{fig:ablation}, Full maintains better performance in both representative metrics, Kendall $\tau_b$ and Top-$k$ imprecision, in the overall macro-average and for most transmission-rate factors.

\begin{table}[!htbp]
\caption{Component ablation results for H-MCGF with fixed fusion. All values are equally aggregated over 15 networks and seven transmission-rate factors; arrows indicate the preferred direction.}
\label{tab:ablation}
\centering
\footnotesize
\begin{tabular*}{\textwidth}{@{\extracolsep{\fill}}lrrrrr@{}}
\toprule
Variant & Kendall $\tau_b\uparrow$ & Spearman $\rho\uparrow$ & Top-$k$ overlap$\uparrow$ & Top-$k$ imprecision$\downarrow$ & $R^2\uparrow$\\
\midrule
Full              & \textbf{0.8435} & \textbf{0.9569} & \textbf{0.7708} & \textbf{0.0298} & \textbf{0.9138}\\
LocalOnly         & 0.7829 & 0.9170 & 0.7352 & 0.0458 & 0.8341\\
FieldOnly         & 0.8012 & 0.9302 & 0.7447 & 0.0385 & 0.8604\\
NoImpedance       & 0.8141 & 0.9424 & 0.7548 & 0.0363 & 0.8848\\
AggregatedSource  & 0.7743 & 0.9196 & 0.5910 & 0.0864 & 0.8391\\
\bottomrule
\end{tabular*}
\end{table}

Full outperforms all four variants on the five metrics. Relative to Full, Kendall $\tau_b$ decreases by 7.2\%, 5.0\%, 3.5\%, and 8.2\% for LocalOnly, FieldOnly, NoImpedance, and AggregatedSource, respectively. Both LocalOnly and FieldOnly are weaker than the complete model, indicating that local mass and the global field are complementary under the current fixed fusion. NoImpedance has the smallest decline, suggesting that heterogeneity-based impedance provides an incremental benefit in the overall results, although its effect is smaller than that of the regional-source representation.

The Top-$k$ overlap of AggregatedSource decreases by 23.3\% relative to Full, while its Top-$k$ imprecision increases to approximately 2.90 times that of Full, making it the variant with the most pronounced degradation in top-node metrics. This result supports the motivation for retaining multiple dispersed regional sources.

\subsection{Computational Efficiency and Scope of Applicability}
\label{sec:efficiency}

Table~\ref{tab:complexity-runtime} summarizes the worst-case time complexity and measured scoring time of each method. The main additional costs of H-MCGF arise from regional medoid search and heterogeneity-weighted shortest paths from all centroids to all nodes.

\begin{table}[!htbp]
\caption{Worst-case time complexity and mean scoring time on the 15 networks.}
\label{tab:complexity-runtime}
\centering
\footnotesize
\begingroup
\begin{tabularx}{\linewidth}{@{}l>{\raggedright\arraybackslash}Xr@{}}
\toprule
Method & Worst-case time complexity & Mean time (s)\\
\midrule
DC      & $O(n+m)$             & 0.0012\\
Ks      & $O(n+m)$             & 0.0116\\
HI      & $O(m\log\Delta)$     & 0.0086\\
CR      & $O(\sum_v k_v^2)$    & 0.1245\\
NPGC    & $O(n(n+m))$          & 0.3103\\
KSG     & $O(n(n+m))$          & 2.0276\\
DGF     & $O(n(n+m))$          & 2.0440\\
LFIC    & $O(n(n+m))$          & 7.2147\\
H-MCGF & $O(n(n+m)+\sum_r T_r+K_c(m+n\log n))$ & 12.8632\\
GBED    & $O(n(m+n\log n))$    & 25.5512\\
\bottomrule
\end{tabularx}
\endgroup
\par\smallskip\parbox{\linewidth}{\footnotesize\raggedright Note: $\Delta$ is the maximum degree, and $T_r=|\mathcal A_r|(|\Eset_r|+|C_r|\log|C_r|)$; measured time does not replace asymptotic complexity.}
\end{table}

Under the same hardware, software, and implementation environment, H-MCGF has mean, median, and maximum runtimes of 12.86, 4.50, and 87.20~s on the 15 networks, respectively; the corresponding GBED times are 25.55, 8.56, and 101.09~s. H-MCGF reduces mean runtime by 49.7\% relative to GBED, is approximately 1.99 times faster, and is faster on 14 of the 15 networks. On the other hand, its mean runtime is still 1.78, 6.34, and 6.29 times that of LFIC, KSG, and DGF, respectively, and is also higher than that of the remaining lightweight baselines.

The maximum runtime occurs on Wiki-Vote, which has the largest number of edges (87.20~s), whereas Oregon-1 AS, which has the largest number of nodes, requires 25.03~s. This shows that practical cost is jointly affected by the numbers of nodes, edges, regions, and centroids. Considering both accuracy and runtime, H-MCGF has a computational cost between GBED and lightweight structural measures but substantially higher accuracy than the lightweight baselines. The current evidence supports its use for offline analysis of medium-scale networks.

\FloatBarrier
\section{Conclusion}
\label{sec:conclusion}

To capture long-range structural effects that local neighborhood information alone cannot adequately characterize, we propose H-MCGF, a heterogeneity-guided multi-centroid gravitational field model that retains local reachability information, defines path impedance from differences in the structural roles of adjacent nodes, and represents structurally coherent core regions through a limited set of equivalent centroids; across 105 experimental settings comprising 15 empirical networks and seven transmission-rate conditions spanning near-threshold to supercritical regimes, H-MCGF achieves a mean Kendall rank correlation of 0.8435 and the highest average Kendall correlation across transmission rates on 11 of the 15 networks, shows generally consistent advantages in Spearman correlation, top-\(k\) influential node identification, and rank-percentile error, and has a lower mean runtime than GBED, the closest-performing baseline; ablation experiments indicate that local reachability and regional field information make complementary contributions, with ranking performance declining when heterogeneity-based path impedance is removed and more substantially when dispersed regional sources are merged, particularly in the identification of highly influential nodes; although the gains vary with network topology, these findings support H-MCGF as an offline structural ranking method for static, unweighted, undirected networks of moderate size and suggest that representing structurally coherent regions through multiple equivalent centroids offers a practical way to combine local structural discrimination with global positional information at moderate computational cost.

\section*{Acknowledgments}
This work was supported in part by the Open Foundation of the State Key Laboratory of Networking and Switching Technology, Beijing University of Posts and Telecommunications (SKLNST-2022-1-15), and in part by the Project of the National Natural Science Foundation of China (U23B20144).

\renewcommand{\bibfont}{\small}

\end{document}